\documentclass[sigconf,natbib=true,screen=true,nonacm]{acmart}

\usepackage{xspace} 

\usepackage{amsthm}
\usepackage{amsmath}  
\usepackage{bm}

\def\eqref#1{equation~\ref{#1}}

\def\1{\bm{1}}

\DeclareMathAlphabet{\mathsfit}{\encodingdefault}{\sfdefault}{m}{sl}
\SetMathAlphabet{\mathsfit}{bold}{\encodingdefault}{\sfdefault}{bx}{n}

\usepackage{hyperref}
\usepackage{amsmath}
\usepackage{graphicx}
\usepackage{multirow}
\usepackage{adjustbox}
\usepackage{tabularx}
\usepackage{booktabs}
\usepackage{tablefootnote}
\usepackage{booktabs}
\usepackage{array}
\usepackage{balance}
\usepackage{multirow}
\usepackage[normalem]{ulem}
\usepackage{color}
\definecolor{lightgray}{RGB}{215,215,215}
\usepackage{colortbl}  
\usepackage{xcolor}
\useunder{\uline}{\ul}{}
\usepackage{subfigure}
\usepackage{algorithm}  
\usepackage{algorithmicx}
\usepackage[noend]{algpseudocode}
\usepackage{xcolor}
\usepackage[inline]{enumitem}
\usepackage{tabularx}
\usepackage[utf8]{inputenc}
\usepackage[english]{babel}
\usepackage{amsthm}
\usepackage{bm}
\usepackage{acronym}
\usepackage{mdframed} 
\usepackage{lipsum}   
\usepackage{url}

\author{Jujia Zhao}
\authornote{Equal contribution.}
\email{j.zhao@liacs.leidenuniv.nl}
\affiliation{
  \institution{Leiden University}
  \city{Leiden}
  \country{Netherlands}
}

\author{Ruihao Yu}
\authornotemark[1]
\email{yrh666@mail.sdu.edu.cn}
\affiliation{
  \institution{Shandong University}
  \city{Jinan}
  \state{Shandong}
  \country{China}
}

\author{Xin Xin}
\email{xinxin@sdu.edu.cn}
\affiliation{
  \institution{Shandong University}
  \city{Jinan}
  \state{Shandong}
  \country{China}
}

\author{Zhumin Chen}
\email{chenzhumin@sdu.edu.cn}
\affiliation{
  \institution{Shandong University}
  \city{Jinan}
  \state{Shandong}
  \country{China}
}

\author{Suzan Verberne}
\email{s.verberne@liacs.leidenuniv.nl}
\affiliation{
  \institution{Leiden University}
  \city{Leiden}
  \country{Netherlands}
}

\author{Zhaochun Ren}
\authornote{Corresponding author.}
\email{z.ren@liacs.leidenuniv.nl}
\affiliation{
  \institution{Leiden University}
  \city{Leiden}
  \country{Netherlands}
}

\setcopyright{none}
\renewcommand{\shortauthors}{Zhao et al.}

\title[Eliciting User Intent through Adaptive Multiple-Choice Questions for Interactive Recommendation]{Eliciting User Intent through Adaptive Multiple-Choice Questions for Interactive Recommendation}

\begin{document}

\begin{abstract}
Interactive recommender systems clarify users' current needs and adapt recommendations through active feedback.
However, free-form interaction makes it difficult for systems to anticipate how possible responses will update their belief about the user, while requiring users to recall, organize, and articulate preferences that may not yet be clearly formed.
To address these challenges, we propose \textbf{ChoiceRec}, a choice-based framework that presents explicit high-level intent hypotheses and asks users to select the one that best matches their current goal.
This constrained response space lets users recognize a preferred intent rather than formulate it from scratch and allows the system to anticipate the effect of each choice before asking a question.
ChoiceRec maintains a Bayesian latent intent memory, constructs decision-sensitive alternatives from recommendation boundaries and memory uncertainty, uses value of information to decide when to ask, and incorporates each choice through a Laplace posterior update.
Across three public datasets, ChoiceRec consistently outperforms SOTA baselines in both ranking performance and interaction effectiveness.

\end{abstract}

\maketitle

\section{Introduction}
\label{sec:introduction}

Recommender systems help users navigate large item spaces by identifying items that match their preferences, thereby reducing information overload and improving the user experience~\cite{adomavicius2005toward}.
However, most existing recommenders remain largely passive, with limited ability to incorporate users' active feedback and adapt recommendations in real time~\cite{gao2021advances}.
Recent advances in large language models (LLMs) and agentic systems make a more interactive recommendation paradigm increasingly feasible~\cite{wu2024survey}.
Under this paradigm, recommenders can engage users in multi-turn interactions, actively clarify their current needs, and iteratively refine recommendations based on newly elicited feedback~\cite{jin2023lending}.
Such interaction is particularly important because users' immediate intent is often context-dependent~\cite{adomavicius2010context}, transient, and only partially captured by historical behavior.

Existing work on interactive recommendation includes two relevant lines of research: conversational recommendation and user-controllable recommendation.
Conversational recommenders engage users in multi-turn dialogue to elicit and refine their needs~\cite{lei2020estimation}.
Early studies often rely on predefined dialogue templates~\cite{gao2021advances}, whereas recent approaches increasingly leverage LLMs to interpret user requests, ask follow-up questions, and generate recommendations or explanations~\cite{kim2026conversational}~\cite{he2023large}.
However, open-ended dialogue requires users to articulate their needs, even when those needs are still taking shape as they browse recommendations.
The second line focuses on user-controllable recommendation, allowing users to directly adjust recommendation behavior through explicit commands or edits to their preference profiles~\cite{wang2022user}~\cite{mysore2023editable}~\cite{carroll2025ctrl}.
By incorporating these controls into the recommendation interface, they allow users to adjust recommendations as their needs evolve during browsing.

However, effective preference elicitation in this setting remains challenging for two reasons.
(1) \textbf{Uncertain feedback interpretation and impact}.
User responses can be difficult to interpret reliably~\cite{cheng2026verbalizing}, as the same need may be expressed in different ways and short or vague feedback may provide only partial evidence about the user's actual intent~\cite{aliannejadi2019asking}. 
This uncertainty makes it difficult to predict how each possible response would change the system's belief about the user and, consequently, how much it would improve subsequent recommendations.
(2) \textbf{Cognitive effort of expressing preferences}.
Open-ended interaction requires users to recall, organize, and verbalize preferences that may not yet be clearly formed~\cite{bettman1998constructive}~\cite{pu2008user}.
Together, these challenges call for an interaction mechanism that can elicit clear and informative feedback with limited user effort~\cite{haugeland2022understanding}, while allowing the system to anticipate the effect of possible responses and update its understanding accordingly.

To address these challenges, we propose \textbf{ChoiceRec}, an interactive recommendation framework that refines user intent through adaptive multiple-choice questions.
Rather than asking users to describe their needs from scratch, ChoiceRec presents several explicit high-level intent hypotheses and allows users to recognize and select the option that best matches their current goal.
This choice-based interaction reduces the effort required to articulate preferences, provides semantically clear feedback, and constrains the response space so that the effect of each possible answer can be anticipated before asking the question.
In this way, preference elicitation becomes a sequential decision process in which the system can optimize both \emph{what} to ask and \emph{when} to ask~\cite{boutilier2002pomdp}.

ChoiceRec realizes this idea through three tightly connected components.
First, the \emph{what-to-ask} module constructs candidate questions from a latent intent memory that represents the system's current belief and uncertainty about the user's intent. 
It focuses on competing intent hypotheses that are most likely to alter the current top-$K$ recommendations, and an LLM verbalizes these hypotheses into clear and distinguishable options.
Second, the \emph{when-to-ask} module evaluates candidate questions using its Value of Information (VOI). 
It considers the possible user choices, estimates how each choice would update the current belief, and asks the question only when the expected reduction in uncertainty justifies the interaction cost.
Third, once the user selects an option, ChoiceRec treats the choice as new evidence and performs a Laplace posterior update over the latent intent memory. 
The updated belief is then used to guide subsequent interactions and provide recommendation results.

Our main contributions are summarized as follows:
\begin{itemize}
    \item We introduce a choice-based interaction paradigm that elicits users' current intent through adaptive multiple-choice questions, replacing open-ended preference articulation with selection among explicit intent hypotheses.
    \item We propose \textbf{ChoiceRec}, a decision-aware framework that integrates \emph{what} to ask, \emph{when} to ask, and \emph{how} to update a Bayesian latent intent memory from each user choice.
    \item Experiments across three public datasets show that ChoiceRec improves ranking performance and interaction effectiveness, while further analyses validate its key components, intent refinement, and interaction fidelity.
\end{itemize}

\section{Related Work}
\label{sec:related_work}

\subsection{Interactive Recommendation}
Interactive recommendation uses explicit user feedback to refine recommendations during interaction.
We discuss two relevant lines of work: conversational recommendation and user-controllable recommendation.

\noindent\textbf{Conversational interaction.}
Conversational recommenders elicit user preferences through multi-turn dialogue~\cite{iovine2020conversational}.
Earlier systems organize interaction around predefined attributes and dialogue actions.
EAR learns when to ask attribute questions or recommend items \cite{lei2020estimation}, while MCMIPL captures multiple user interests through multiple-choice questions over predefined attribute instances \cite{zhang2022multiple}.
More recent methods use LLMs to generate questions and interpret natural-language feedback, extending elicitation beyond fixed dialogue schemas \cite{austin2024bayesian}.
These approaches expand how users can express their preferences, but organize preference elicitation primarily around dialogue.
A dialogue-centered workflow may be less natural when users discover and refine their needs while browsing recommendations.
ChoiceRec targets this browsing-centered setting by embedding multiple-choice clarification into the recommendation process, allowing users to select among intent alternatives grounded in the current recommendation state.

\noindent\textbf{User-controllable recommendation.}
User-controllable recommenders expose mechanisms through which users can directly adjust recommendation behavior.
UCRS supports control at multiple granularities to mitigate filter bubbles \cite{wang2022user}, while LACE allows users to edit interpretable preference profiles \cite{mysore2023editable}.
RecBot incorporates natural-language commands into recommendation feeds \cite{tang2026interactive}, and CTRL-Rec enables users to steer recommendations through natural-language preferences \cite{carroll2025ctrl}.
These methods give users explicit control over recommendation outcomes, but require them to formulate commands or identify how their profiles should change.
ChoiceRec complements this form of control by proactively presenting explicit intent options for users to select, using their choices to guide subsequent recommendations toward their current needs.

\subsection{Adaptive Preference Elicitation}
In interactive recommendation, adaptive preference elicitation determines which questions to ask based on the feedback collected so far~\cite{jain2026decisive}.
Existing methods use different criteria to identify useful queries~\cite{chajewska2000making}~\cite{viappiani2010optimal}.
Bayesian pairwise elicitation evaluates comparison queries using value-of-information heuristics under a utility belief model \cite{guo2010real}, while bandit-based elicitation balances exploration and exploitation to learn user preferences \cite{christakopoulou2016towards}.
More recently, PEBOL uses Bayesian optimization acquisition strategies to guide question generation \cite{austin2024bayesian}, while OPEN applies Bayesian optimal experimental design to select questions that maximize expected information gain \cite{handa2024bayesian}.
These approaches adapt query selection to the current preference belief, providing a foundation for acquiring useful feedback through interaction.

ChoiceRec places particular emphasis on constructing the intent alternatives presented to users: it derives them dynamically from items selected according to the current ranking and intent uncertainty, grounding clarification in semantic distinctions relevant to the evolving ranking.
It then uses expected information gain to determine whether asking about these alternatives justifies the interaction cost.

\section{Problem Formulation}
\label{sec:preliminaries}

Let $\mathcal{I}={\{i_1,i_2,\ldots,i_N\}}$ denote the item corpus, where $N$ is the number of items.
For user $u$, the system observes a chronological interaction history $H_u=(i_1^u,i_2^u,\ldots,i_m^u)$, where $i_j^u\in\mathcal{I}$ denotes the item involved in the $j$-th interaction.

We consider an interactive recommendation setting in which users browse a recommendation feed and may be asked multiple-choice questions to clarify their current needs.
The system uses the resulting feedback to refine subsequent recommendations.
Let $S_t$ denote the system's representation of the user's preferences at round $t$.
The initial state $S_0$ is derived from $H_u$, while later states incorporate additional behavioral interactions and clarification responses.
Given $S_t$, the system produces an ordered list of $K$ items from $\mathcal{I}$:
\begin{equation}
R_t=\mathcal{F}(S_t),
\end{equation}
where $\mathcal{F}$ is the recommendation function.
The initial feed $R_0$ is presented before any clarification.

At each round $t$, the system decides whether to deliver a clarification question based on the current user state and recommendation feed.
Let $b_t\in\{0,1\}$ denote this decision, with $b_t=1$ indicating that a question is delivered.
When clarification is requested, the system presents a multiple-choice question represented by its options:
\begin{equation}
    Q_t=\mathcal{G}(S_t,R_t)
    =\left(q_t^{(1)},\ldots,q_t^{(N_{\mathrm{opt}})}\right),
\end{equation}
where $\mathcal{G}$ is the question-generation function and $N_{\mathrm{opt}}$ is the number of options.
The user selects an option
\begin{equation}
    q_t^{\mathrm{choose}}
    \in\left\{q_t^{(1)},\ldots,q_t^{(N_{\mathrm{opt}})}\right\},
\end{equation}
which is treated as explicit preference feedback.

The system then incorporates the selected option and any newly observed behavioral interactions into the user state:
\begin{equation}
    S_{t+1}
    =\mathcal{U}\left(S_t,Q_t,q_t^{\mathrm{choose}},\Delta H_{t+1}\right),
    \qquad
    R_{t+1}=\mathcal{F}(S_{t+1}),
\end{equation}
where $\mathcal{U}$ is the state-update function and $\Delta H_{t+1}$ denotes the behavioral interactions observed before the next round.
When no question is delivered, $Q_t$ and $q_t^{\mathrm{choose}}$ are absent, and the state is updated only if new behavioral feedback is available.
The process allows up to $T_{\max}$ interaction rounds, with the aim of improving recommendation relevance while limiting clarification effort.
\section{Method}
\label{sec:method}

\begin{figure*}
\setlength{\abovecaptionskip}{0cm}
\setlength{\belowcaptionskip}{0cm}
    \centering    \includegraphics[width=0.85\linewidth]{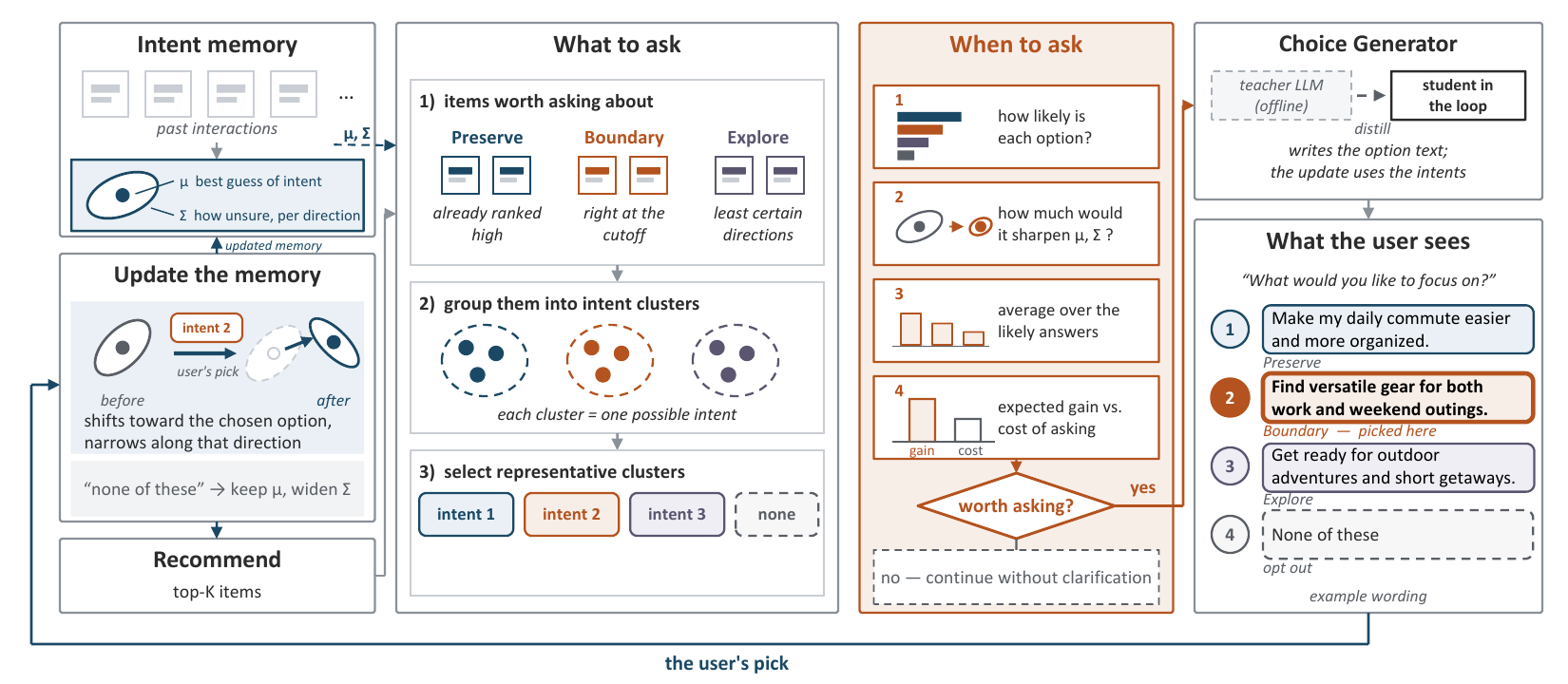}
    \caption{Overview of ChoiceRec. The system maintains an intent memory from the observed history, constructs decision-sensitive intent hypotheses, determines whether clarification is worthwhile, and uses the resulting user choice to update the intent memory and generate the next recommendation feed.}
    \label{fig:ChoiceRec-overview}
\end{figure*}

To address the uncertainty and cognitive burden in interactive preference elicitation, we propose \textbf{ChoiceRec}, a choice-based interactive recommendation framework that clarifies user intent through adaptive multiple-choice questions.
ChoiceRec maintains an intent memory to represent the current estimate of user intent and its uncertainty.
Based on this latent memory, ChoiceRec first determines \emph{what to ask} by constructing decision-sensitive intent hypotheses, and then determines \emph{when to ask} by evaluating whether the resulting question provides sufficient Value of Information (VOI) to justify the interaction.
When clarification is triggered, the user’s selected choice is incorporated into the intent memory, which is then used to produce the next recommendation.
The full diagram is illustrated in Figure~\ref{fig:ChoiceRec-overview}.

\subsection{Intent Memory Modeling}
\label{subsec:intent-memory}

To support adaptive preference elicitation, ChoiceRec maintains an intent memory as part of the user state $S_t$, representing both the user's current intent and the associated uncertainty.
The intent estimate provides the basis for identifying relevant preference directions, while the uncertainty supports subsequent choice construction and ask decisions.

Specifically, at interaction round $t$, we model the user's latent intent as an unobserved vector $\theta\in\mathbb{R}^{d}$ in the item embedding space.
Since the latent intent cannot be observed directly, ChoiceRec maintains a Gaussian belief over $\theta$, parameterized by the intent memory
$M_t=(\mu_t,\Sigma_t)$:
\begin{equation}
\label{eq:intent-memory}
M_t=(\mu_t,\Sigma_t),
\qquad
\theta\mid M_t
\sim
\mathcal{N}(\mu_t,\Sigma_t).
\end{equation}
where $\mu_t\in\mathbb{R}^{d}$ is the current estimate of the user's intent, and $\Sigma_t\in\mathbb{R}^{d\times d}$ represents the uncertainty of this estimate across semantic directions.

Before any clarification interaction, i.e., at round $t=0$, we initialize the intent estimate from the user's observed interaction history
$H_u=(i_1^u,\ldots,i_m^u)$.
Specifically, we average the corresponding item embeddings:
\begin{equation}
\bar{e}_u
=
\frac{1}{m}
\sum_{j=1}^{m} e_{i_j^u},
\end{equation}
where $e_{i_j^u}\in\mathbb{R}^{d}$ denotes the embedding of the $j$-th historical interacted item.
The initial intent estimate is obtained by normalization:
\begin{equation}
\mu_0
=
\frac{\bar{e}_u}{\|\bar{e}_u\|_2}.
\end{equation}

We initialize the corresponding uncertainty with an isotropic covariance:
\begin{equation}
\Sigma_0
=
\sigma_0^2 I_d,
\end{equation}
where $\sigma_0>0$ controls the initial uncertainty level and
$I_d\in\mathbb{R}^{d\times d}$ is the $d$-dimensional identity matrix.
As explicit choice feedback is subsequently incorporated, the covariance is updated to capture different levels of uncertainty across semantic directions.
The intent memory is subsequently refined with explicit user choice feedback, as described in Section~\ref{subsec:memory-update}.

\subsection{What to Ask: Decision-Sensitive Choice Construction}
\label{subsec:what-to-ask}
Given the current intent memory, ChoiceRec determines what to ask by constructing intent alternatives that are plausible for the user and relevant to the current recommendation decision.
To construct these alternatives, ChoiceRec first selects items using three complementary signals: Preserve, Boundary, and Explore.
It then groups the selected items into semantically coherent intent clusters and selects representative clusters to define the intent options.

\subsubsection{Decision-Sensitive Item Selection}

Clarification should elicit feedback that can either confirm the current ranking or reveal plausible alternatives that may change it.
Accordingly, at interaction round $t$, we form the selected item set
\begin{equation}
\label{eq:frontier}
F_t
=
F_t^{\mathrm{pre}}
\cup
F_t^{\mathrm{bdry}}
\cup
F_t^{\mathrm{exp}},
\end{equation}
where the three components contribute top-ranked items, items near the current recommendation cutoff, and plausible items along uncertain semantic directions, respectively.
Because these components depend on the current ranking and intent memory, ChoiceRec reselects the items at each interaction round.

Let $\pi_t(r)$ denote the item at rank $r$ in the current recommendation ranking.
The Preserve component selects the current top-ranked items:
\begin{equation}
\label{eq:frontier-preserve}
F_t^{\mathrm{pre}}
=
\left\{
\pi_t(r)
\mid
1\leq r\leq k_{\mathrm{pre}}
\right\},
\end{equation}
where $k_{\mathrm{pre}}$ controls the number of items selected by Preserve.

The Boundary component selects items near the current recommendation cutoff, where small changes in the estimated intent may change whether an item is recommended:
\begin{equation}
\label{eq:frontier-boundary}
F_t^{\mathrm{bdry}}
=
\left\{
\pi_t(r)
\mid
b_{\min}\leq r\leq b_{\max}
\right\},
\end{equation}
where $b_{\min}$ and $b_{\max}$ specify the rank interval around the recommendation boundary.

The Explore component captures plausible directions that remain insufficiently resolved.
After clarification feedback has been incorporated, we measure the directional uncertainty of candidate item $i$ as
\begin{equation}
\label{eq:item-uncertainty}
\xi_t(i)
=
\sqrt{
\max
\left(
e_i^\top \Sigma_t e_i,
0
\right)
},
\end{equation}
where $e_i\in\mathbb{R}^{d}$ is the embedding of item $i$ and
$\Sigma_t$ is the covariance of the current intent memory.
A larger $\xi_t(i)$ indicates greater uncertainty along the semantic direction represented by item $i$, and
$F_t^{\mathrm{exp}}$ therefore favors candidates with high directional uncertainty.
Together, the selected items represent supported preferences, decision-sensitive alternatives, and directions that may benefit from further clarification.

\subsubsection{Intent Cluster Construction}

The selected items $F_t$ identify decision-relevant semantic directions, while clarification requires a small set of coherent intent alternatives.
We therefore group the selected items into intent clusters and select the clusters that best capture the complementary signals.
This allows the resulting choices to adapt to the semantic structure of the selected items and to the user's current intent state.

Specifically, we apply K-Means clustering to the normalized embeddings of the items in $F_t$:
\begin{equation}
\label{eq:intent-clustering}
\left\{
\mathcal{I}_1,\ldots,\mathcal{I}_c
\right\}
=
\operatorname{KMeans}
\left(
\left\{
e_i \mid i\in F_t
\right\};
c
\right),
\end{equation}
where $c$ is the number of intent clusters and
$\mathcal{I}_r$ contains the selected items assigned to cluster $r$.
Each cluster is represented by the normalized mean of its representative item embeddings:
\begin{equation}
\label{eq:intent-cluster-prototype}
p_r
=
\operatorname{Normalize}
\left(
\frac{1}{|\mathcal{E}_r|}
\sum_{i\in\mathcal{E}_r} e_i
\right),
\end{equation}
where $\mathcal{E}_r\subseteq\mathcal{I}_r$ is the set of representative items selected from cluster $r$, and $p_r\in\mathbb{R}^{d}$ is its prototype.
It is obtained by L2-normalizing the mean of the representative item embeddings.

We select cluster candidates for the three clarification roles.
For \textit{Preserve}, we select the cluster with the largest
proportion of items in the current top-10 recommendations.
For \textit{Explore}, we select the cluster with the highest
mean directional uncertainty $\xi_t(i)$ over its member items.
For \textit{Boundary}, we select an alternative cluster to
the Preserve cluster using a deterministic priority rule
based on top-10 overlap, similarity to the observed history, and directional uncertainty.
History similarity is the mean cosine similarity between cluster item embeddings and the normalized mean history embedding.
We select distinct clusters from these candidates to form the intent options.
The resulting intent options reflect the current semantic
structure of the selected items rather than a fixed mapping
from item-selection signals to options.

Let
$\mathcal{R}_t=\{r_1,\ldots,r_{N_{\mathrm{opt}}-1}\}$
denote the selected cluster indices, where $N_{\mathrm{opt}}$ is the total number of options and $N_{\mathrm{opt}}-1$ is the number of ordinary (not \textsc{None}) intent options.
We collect the selected cluster prototypes as
\begin{equation}
\label{eq:hypothesis-set}
\mathcal{H}_t
=
\left(
p_{r_1},
\ldots,
p_{r_{N_{\mathrm{opt}}-1}}
\right).
\end{equation}
Because none of the selected clusters may match the user's current intent, we additionally include a fixed \textsc{None} option, allowing the user to reject all proposed alternatives rather than select an unsuitable one.
Each prototype $p_{r_j}$ corresponds to the option $q_t^{(j)}$ in $Q_t$, while the final option $q_t^{(N_{\mathrm{opt}})}$ is the fixed \textsc{None} option.
The option text is generated only when clarification is requested.

\subsection{When to Ask: Value of Information Decision}
\label{subsec:when-to-ask}
Not every clarification opportunity is worth an additional interaction.
Frequent questioning increases user effort and system cost, especially when the expected feedback provides little new information about the user's intent.
ChoiceRec therefore evaluates the Value of Information (VOI) of the selected clusters before generating a natural-language question.
We first estimate the expected reduction in intent uncertainty under possible user responses and compare it with the interaction cost.
Only when clarification is worthwhile do we generate and deliver the multiple-choice question.

\subsubsection{Value of Information Estimation}

To estimate the value of clarification, ChoiceRec first predicts how likely the user is to select each intent option.
For a possible latent intent $\theta$, we compute the score of option $j$ from the prototype of its underlying intent cluster:
\begin{equation}
\label{eq:choice-logit}
z_{t,j}(\theta)
=
\frac{
p_{r_j}^{\top}\theta
}{
\tau
},
\qquad
j\in\{1,\ldots,N_{\mathrm{opt}}-1\},
\end{equation}
where $p_{r_j}$ is the L2-normalized mean of the representative item embeddings in the $j$-th selected intent cluster,
$N_{\mathrm{opt}}-1$ is the number of intent options, and
$\tau>0$ is a temperature parameter controlling the sensitivity of the response distribution.
A larger $z_{t,j}(\theta)$ indicates stronger alignment between the latent intent and the cluster underlying option $j$.

For the \textsc{None} response, we first find the selected cluster that is most closely aligned with the current intent estimate:
\begin{equation}
\label{eq:max-choice-alignment}
m_t
=
\max_{j\in\{1,\ldots,N_{\mathrm{opt}}-1\}}
p_{r_j}^{\top}\mu_t,
\end{equation}
where $\mu_t$ is the mean of the current intent memory.
The corresponding logit is
\begin{equation}
\label{eq:none-logit}
z_{t,N_{\mathrm{opt}}}(\theta)
=
b_{\mathrm{none}}
+
\frac{
\delta_{\mathrm{none}}-m_t
}{
\tau_{\mathrm{none}}
},
\end{equation}
where $b_{\mathrm{none}}$ is a bias term,
$\delta_{\mathrm{none}}$ specifies the alignment threshold for the \textsc{None} response, and
$\tau_{\mathrm{none}}>0$ controls its sensitivity.
Thus, \textsc{None} becomes more likely when no selected cluster aligns well with the current intent estimate.

Let
\begin{equation}
\mathcal{A}
=
\{1,\ldots,N_{\mathrm{opt}}\}
\end{equation}
denote the option indices, where index $j$ corresponds to option $q_t^{(j)}$.
Given latent intent $\theta$, the probability of response at index $j\in\mathcal{A}$ is obtained by normalizing the corresponding logits:
\begin{equation}
\label{eq:response-model}
p_{\mathrm{resp}}
(j\mid\theta,\mathcal{H}_t)
=
\frac{
\exp(z_{t,j}(\theta))
}{
\sum_{\ell\in\mathcal{A}}
\exp(z_{t,\ell}(\theta))
},
\end{equation}
where $\mathcal{H}_t$ contains the selected cluster prototypes defined in the previous subsection, and
$z_{t,N_{\mathrm{opt}}}(\theta)$ is used for the \textsc{None} response and is independent of $\theta$ for a fixed intent memory.

Since the latent intent $\theta$ is uncertain, we further marginalize the response probability over the current Gaussian intent memory:
\begin{equation}
\label{eq:marginal-choice-prob}
\rho_t(j)
=
\mathbb{E}_{\theta\sim\mathcal{N}(\mu_t,\Sigma_t)}
\left[
p_{\mathrm{resp}}
(j\mid\theta,\mathcal{H}_t)
\right],
\end{equation}
where $\rho_t(j)$ is the predicted probability of selecting option $q_t^{(j)}$ under the current intent memory.
We approximate this expectation using Monte Carlo samples from
$\mathcal{N}(\mu_t,\Sigma_t)$.

We next estimate how much each possible response would reduce intent uncertainty.
Because the intent memory is represented as a Gaussian belief, its differential entropy provides a scalar measure of the overall uncertainty encoded by its covariance:
\begin{equation}
\label{eq:memory-entropy}
H[M_t]
=
\frac{1}{2}
\left[
d\log(2\pi e)
+
\log|\Sigma_t|
\right],
\end{equation}
where $d$ is the dimensionality of the latent intent space and
$|\Sigma_t|$ denotes the determinant of the covariance matrix.

For each possible response $j\in\mathcal{A}$, we obtain the corresponding updated intent memory $M_{t+1}^{(j)}$ using the update rules in Section 4.4.
The expected information gain of asking is then
\begin{equation}
\label{eq:information-gain}
\operatorname{IG}(\mathcal{H}_t)
=
H[M_t]
-
\sum_{j\in\mathcal{A}}
\rho_t(j)
H[M_{t+1}^{(j)}].
\end{equation}
This quantity measures the expected reduction in intent uncertainty after receiving the user's response.

Information gain alone would favor additional interaction whenever any uncertainty can be reduced, even when the benefit is small.
We therefore account for the cost of an additional clarification turn:
\begin{equation}
\label{eq:voi}
\operatorname{VOI}(\mathcal{H}_t)
=
\operatorname{IG}(\mathcal{H}_t)
-
c_{\mathrm{ask}},
\end{equation}
where $c_{\mathrm{ask}}\geq0$ represents the interaction cost associated with requesting additional feedback.
The ask decision is
\begin{equation}
\label{eq:ask-policy}
b_t
=
\mathbb{I}
\left[
\operatorname{VOI}(\mathcal{H}_t)>0
\right],
\end{equation}
where, in the absence of intervention by additional gating rules, $b_t=1$ triggers clarification and $b_t=0$ continues without an additional question.
Each round incorporates newly available item-level behavioral feedback into the user state, while the when-to-ask policy independently controls question delivery, so skipping a question neither interrupts behavioral updates nor ends the session.

\subsubsection{Natural-Language Choice Generation}

The selected intent clusters are represented in the latent semantic space and therefore need to be translated into user-readable choices before interaction.
When $b_t=1$, ChoiceRec invokes a local \emph{choice generator} to convert the selected intent clusters into a concise natural-language multiple-choice question $Q_t=(q_t^{(1)},\ldots,q_t^{(N_{\mathrm{opt}})})$.
The generator conditions on the representative item information associated with each selected cluster and produces natural-language descriptions of the corresponding intent alternatives together with the fixed \textsc{None} option.

To reduce the cost of relying on a large online language model during interaction, we distill the choice generator from a stronger teacher model.
Specifically, we use DeepSeek to generate supervision that maps selected intent clusters and their representative item information to natural-language questions and choices.
We then fine-tune Qwen2.5-1.5B-Instruct\footnote{\url{https://huggingface.co/Qwen/Qwen2.5-1.5B-Instruct}} on this supervision using QLoRA~\cite{dettmers2023qlora} with an assistant-only causal language modeling objective.
At inference time, the distilled choice generator is invoked only after the VOI decision requests clarification, providing an efficient interface between the selected intent clusters and the user.

\subsection{Memory Update and Recommendation}
\label{subsec:memory-update}
After clarification, the user's selected option provides explicit evidence about the current intent.
ChoiceRec incorporates this feedback into the intent memory and then uses the updated memory to produce the next recommendation.
We first describe how the selected choice updates the Gaussian belief and then explain how the updated belief is used for recommendation.

\subsubsection{Memory Update from User Choice}

When the user selects an intent option, the selected natural-language choice is mapped back to its underlying intent cluster.
Let $q_t^{\mathrm{choose}}=q_t^{(j)}$ indicate that the user selects the $j$-th intent option, where
$j\in\{1,\ldots,N_{\mathrm{opt}}-1\}$.
We collect the cluster prototypes underlying the presented options as
\begin{equation}
\label{eq:choice-matrix}
X_t
=
\left[
p_{r_1},\ldots,p_{r_{N_{\mathrm{opt}}-1}}
\right]^\top
\in
\mathbb{R}^{(N_{\mathrm{opt}}-1)\times d},
\end{equation}
where $p_{r_j}\in\mathbb{R}^{d}$ is the L2-normalized mean of the representative item embeddings in the cluster underlying the $j$-th presented intent option, and each row of $X_t$ represents one presented option.

Given a possible latent intent $\theta$, we model the selected option as evidence that its underlying cluster is preferred over the clusters represented by the other options:
\begin{equation}
\label{eq:update-likelihood}
p(q_t^{\mathrm{choose}}=q_t^{(j)}\mid\theta,\mathcal{H}_t,q_t^{\mathrm{choose}}\neq q_t^{(N_{\mathrm{opt}})})
=
\operatorname{softmax}
\left(
\frac{X_t\theta}{\tau}
\right)_j,
\end{equation}
where $\tau>0$ is the temperature parameter and
$\mathcal{H}_t$ contains the selected cluster prototypes.
The likelihood increases when $\theta$ is more strongly aligned with the selected cluster than with the clusters underlying the other options.

We combine this choice likelihood with the current intent memory to obtain the posterior belief over the latent intent:
\begin{equation}
\label{eq:intent-posterior}
\begin{aligned}
&p(\theta\mid M_t,\mathcal{H}_t,
q_t^{\mathrm{choose}}=q_t^{(j)}) \\
&\quad\propto
p\bigl(q_t^{\mathrm{choose}}=q_t^{(j)}
\mid\theta,\mathcal{H}_t, \\
&\qquad\quad
q_t^{\mathrm{choose}}\neq q_t^{(N_{\mathrm{opt}})}\bigr)
\,\mathcal{N}(\theta;\mu_t,\Sigma_t).
\end{aligned}
\end{equation}
The first term captures the evidence provided by the current choice, while the Gaussian term represents the belief accumulated before receiving that feedback.

Because the softmax likelihood is not conjugate to the Gaussian prior, the resulting posterior does not retain a closed-form Gaussian representation.
To preserve the Gaussian intent memory used throughout ChoiceRec, we approximate the posterior using a Laplace approximation.
Let $\ell_t(\theta)$ denote the log posterior in Equation~\ref{eq:intent-posterior}.
The updated mean is the posterior mode, and the covariance is obtained from its local curvature:
\begin{equation}
\label{eq:laplace-update}
\begin{aligned}
\mu_{t+1}
&=\arg\max_{\theta}\ell_t(\theta),\\
\Sigma_{t+1}
&=\left[-\nabla_{\theta}^{2}\ell_t(\mu_{t+1})+\epsilon I_d\right]^{-1},
\end{aligned}
\end{equation}
where $\nabla_{\theta}^{2}\ell_t(\mu_{t+1})$ is the Hessian evaluated at the updated mean, $\epsilon>0$ provides numerical stabilization, and $I_d$ is the identity matrix.
The update shifts the intent estimate toward directions consistent with the selected option and reduces uncertainty primarily along semantic directions that distinguish the presented candidates.
Appendix~\ref{app:posterior-update} provides the expanded expressions.

If the user selects \textsc{None}, i.e., $q_t^{\mathrm{choose}}=q_t^{(N_{\mathrm{opt}})}$, none of the presented intent options provides a reliable direction for updating the intent estimate.
We therefore keep the mean unchanged and increase the uncertainty:
\begin{equation}
\label{eq:none-update}
\mu_{t+1}
=
\mu_t,
\qquad
\Sigma_{t+1}
=
\alpha_{\mathrm{none}}\Sigma_t,
\qquad
\alpha_{\mathrm{none}}>1,
\end{equation}
where $\alpha_{\mathrm{none}}$ controls the increase in uncertainty after a \textsc{None} response.
This allows subsequent rounds to consider a broader set of intent directions without introducing an unsupported shift in the estimated intent.

\subsubsection{Recommendation Update}

The updated intent memory
$M_{t+1}=(\mu_{t+1},\Sigma_{t+1})$
is then used to update the recommendation.
For each unseen candidate item $i$, ChoiceRec computes
\begin{equation}
\label{eq:memory-score}
s_{t+1}(i)
=
e_i^\top\mu_{t+1}
+
\lambda_{\mathrm{exp}}
\sqrt{
\max
\left(
e_i^\top\Sigma_{t+1}e_i,
0
\right)
},
\end{equation}
where $e_i$ is the item embedding and
$\lambda_{\mathrm{exp}}\geq0$ controls the contribution of uncertainty to the recommendation score.
The first term measures alignment with the updated intent estimate, while the second term allows plausible but less resolved directions to remain available for exploration.

Sorting unseen items by $s_{t+1}(i)$ gives the updated ranking
\begin{equation}
\pi_{t+1}
=
\operatorname{argsort}_{i\in
\mathcal{I}\setminus\mathcal{I}_{\mathrm{seen}}}
\left[
-s_{t+1}(i)
\right],
\end{equation}
where $\mathcal{I}$ is the item catalog and
$\mathcal{I}_{\mathrm{seen}}$ contains items from the user's interactions available to the system.
The next recommendation feed is
\begin{equation}
R_{t+1}
=
\pi_{t+1}[1:K],
\end{equation}
where $K$ is the recommendation size.

The updated intent memory and recommendation state are carried into the next interaction round, where ChoiceRec repeats the decision-sensitive item selection and reassesses whether further clarification is worthwhile.
The interaction terminates when the maximum interaction budget is reached.

\section{Experiments}
\label{sec:experiments}
\begin{table*}[!tp]
\centering
\small
\setlength{\tabcolsep}{3pt}
\renewcommand{\arraystretch}{1.0}
\caption{Main comparison on all three datasets. Best overall results are shown in bold, and the best baseline results are underlined. A superscript * indicates that the best result is significantly better than the second-best result under a $t$-test with $p<0.01$.}
\label{tab:main-results}

\begin{tabular*}{\textwidth}{@{\extracolsep{\fill}}l*{12}{c}@{}}
\toprule
\multicolumn{13}{c}{\textbf{Ranking performance}} \\
\midrule
Method
& \multicolumn{4}{c}{Book}
& \multicolumn{4}{c}{MovieLens}
& \multicolumn{4}{c}{LastFM} \\
\cmidrule(lr){2-5}\cmidrule(lr){6-9}\cmidrule(lr){10-13}
& \multicolumn{2}{c}{Recall$\uparrow$}
& \multicolumn{2}{c}{NDCG$\uparrow$}
& \multicolumn{2}{c}{Recall$\uparrow$}
& \multicolumn{2}{c}{NDCG$\uparrow$}
& \multicolumn{2}{c}{Recall$\uparrow$}
& \multicolumn{2}{c}{NDCG$\uparrow$} \\
\cmidrule(lr){2-3}\cmidrule(lr){4-5}\cmidrule(lr){6-7}\cmidrule(lr){8-9}\cmidrule(lr){10-11}\cmidrule(lr){12-13}
& @5 & @10 & @5 & @10
& @5 & @10 & @5 & @10
& @5 & @10 & @5 & @10 \\
\midrule

NCF
& 0.0013 & 0.0032 & 0.0017 & 0.0026
& 0.0087 & 0.0162 & 0.0214 & 0.0225
& 0.0240 & 0.0389 & 0.0345 & 0.0388 \\

SASRec
& 0.0006 & 0.0016 & 0.0013 & 0.0016
& 0.0081 & 0.0161 & 0.0175 & 0.0191
& 0.0004 & 0.0008 & 0.0004 & 0.0006 \\

TIGER
& 0.0074 & 0.0146 & 0.0101 & 0.0130
& 0.0119 & \underline{0.0223} & 0.0246 & \underline{0.0270}
& 0.0202 & 0.0362 & 0.0262 & 0.0320 \\

\midrule

MCMIPL
& 0.0005 & 0.0010 & 0.0006 & 0.0009
& 0.0018 & 0.0038 & 0.0057 & 0.0061
& 0.0012 & 0.0021 & 0.0012 & 0.0016 \\

PEBOL
& 0.0057 & 0.0115 & 0.0077 & 0.0101
& 0.0071 & 0.0138 & 0.0145 & 0.0163
& 0.0240 & 0.0514 & 0.0282 & 0.0412 \\

MACRS
& \underline{0.0082} & \underline{0.0150}
& \underline{0.0106} & \underline{0.0132}
& 0.0071 & 0.0129 & 0.0154 & 0.0161
& 0.0301 & 0.0590 & 0.0364 & 0.0488 \\

AFL
& 0.0072 & 0.0108 & 0.0104 & 0.0113
& \underline{0.0126} & 0.0202 & \underline{0.0271} & 0.0261
& \underline{0.0441} & 0.0640
& \underline{0.0602} & \underline{0.0654} \\

\midrule

TAIRA
& 0.0022 & 0.0045 & 0.0030 & 0.0039
& 0.0033 & 0.0061 & 0.0075 & 0.0078
& 0.0137 & 0.0272 & 0.0156 & 0.0221 \\

InteRecAgent
& 0.0072 & 0.0128 & 0.0098 & 0.0118
& 0.0066 & 0.0121 & 0.0134 & 0.0147
& 0.0400 & \underline{0.0701} & 0.0516 & 0.0633 \\

MACRec
& 0.0068 & 0.0116 & 0.0090 & 0.0105
& 0.0090 & 0.0149 & 0.0178 & 0.0178
& 0.0233 & 0.0452 & 0.0301 & 0.0397 \\

iAgent
& 0.0074 & 0.0136 & 0.0102 & 0.0126
& 0.0076 & 0.0131 & 0.0154 & 0.0159
& 0.0420 & 0.0681 & 0.0526 & 0.0620 \\

\midrule

\textbf{ChoiceRec}
& \textbf{0.0285}$^{*}$ & \textbf{0.0460}$^{*}$
& \textbf{0.0363}$^{*}$ & \textbf{0.0426}$^{*}$
& \textbf{0.0145} & \textbf{0.0284}$^{*}$
& \textbf{0.0316}$^{*}$ & \textbf{0.0343}$^{*}$
& \textbf{0.1025}$^{*}$ & \textbf{0.1591}$^{*}$
& \textbf{0.1336}$^{*}$ & \textbf{0.1525}$^{*}$ \\

\bottomrule
\end{tabular*}

\vspace{0.4em}

\begin{tabular*}{\textwidth}{@{\extracolsep{\fill}}l*{12}{c}@{}}
\toprule
\multicolumn{13}{c}{\textbf{Interaction effectiveness}} \\
\midrule
Method
& \multicolumn{4}{c}{Book}
& \multicolumn{4}{c}{MovieLens}
& \multicolumn{4}{c}{LastFM} \\
\cmidrule(lr){2-5}\cmidrule(lr){6-9}\cmidrule(lr){10-13}
& \multicolumn{2}{c}{AR$\downarrow$}
& \multicolumn{2}{c}{PR$\uparrow$}
& \multicolumn{2}{c}{AR$\downarrow$}
& \multicolumn{2}{c}{PR$\uparrow$}
& \multicolumn{2}{c}{AR$\downarrow$}
& \multicolumn{2}{c}{PR$\uparrow$} \\
\cmidrule(lr){2-3}\cmidrule(lr){4-5}\cmidrule(lr){6-7}\cmidrule(lr){8-9}\cmidrule(lr){10-11}\cmidrule(lr){12-13}
& @5 & @10 & @5 & @10
& @5 & @10 & @5 & @10
& @5 & @10 & @5 & @10 \\
\midrule

NCF
& 15.8660 & 15.6890 & 0.0084 & 0.0195
& 14.5170 & 13.4340 & 0.0927 & 0.1604
& 13.9380 & 12.9090 & 0.1288 & 0.1932 \\

SASRec
& 15.9110 & 15.7920 & 0.0055 & 0.0130
& 14.7260 & 13.7620 & 0.0796 & 0.1399
& 15.9640 & 15.9260 & 0.0022 & 0.0047 \\

TIGER
& 15.2786 & 14.6331 & 0.0451 & 0.0854
& 14.2267 & 12.9754 & 0.1108 & 0.1890
& 14.1715 & 13.1133 & 0.1143 & 0.1804 \\

\midrule

MCMIPL
& 15.9470 & 15.8910 & 0.0033 & 0.0068
& 15.5490 & 15.1220 & 0.0282 & 0.0549
& 15.8930 & 15.8090 & 0.0067 & 0.0119 \\

PEBOL
& 14.9270 & 14.2130 & 0.0766 & 0.1272
& 14.1000 & 13.1050 & 0.1508 & 0.2238
& 12.2830 & \underline{9.6616}
& 0.2662 & \underline{0.4385} \\

MACRS
& 14.7860 & 14.0450 & 0.0799 & 0.1294
& 13.9840 & 12.9510 & 0.1295 & 0.1971
& 13.0430 & 10.9830 & 0.1958 & 0.3331 \\

AFL
& \underline{14.6981} & \underline{13.7956}
& \underline{0.0843} & \underline{0.1418}
& \underline{13.3531} & \underline{12.0037}
& \underline{0.1733} & \underline{0.2598}
& \underline{11.2735} & 9.9169
& \underline{0.3135} & 0.4001 \\

\midrule

TAIRA
& 15.7773 & 15.5570 & 0.0139 & 0.0277
& 15.4611 & 15.0452 & 0.0337 & 0.0597
& 14.8835 & 13.9773 & 0.0698 & 0.1264 \\

InteRecAgent
& 15.3370 & 14.8560 & 0.0414 & 0.0715
& 15.0000 & 14.2210 & 0.0625 & 0.1112
& 12.7180 & 10.8610 & 0.2051 & 0.3212 \\

MACRec
& 15.4203 & 15.0255 & 0.0362 & 0.0609
& 14.9076 & 14.2921 & 0.0683 & 0.1067
& 14.1909 & 12.7282 & 0.1131 & 0.2045 \\

iAgent
& 15.3090 & 14.8080 & 0.0432 & 0.0745
& 14.9340 & 14.2230 & 0.0667 & 0.1110
& 12.5500 & 10.8900 & 0.2156 & 0.3194 \\

\midrule

\textbf{ChoiceRec}
& \textbf{12.7461}$^{*}$ & \textbf{10.9032}$^{*}$
& \textbf{0.3004}$^{*}$ & \textbf{0.4542}$^{*}$
& \textbf{12.6800}$^{*}$ & \textbf{10.8922}$^{*}$
& \textbf{0.2397}$^{*}$ & \textbf{0.3636}$^{*}$
& \textbf{7.0279}$^{*}$ & \textbf{4.8586}$^{*}$
& \textbf{0.6566}$^{*}$ & \textbf{0.7828}$^{*}$ \\

\bottomrule
\end{tabular*}

\end{table*}

We address the following research questions:
\begin{itemize}[leftmargin=*,nosep]
    \item \textbf{RQ1:} How effective and efficient is ChoiceRec compared with existing methods?
    \item \textbf{RQ2:} How do ChoiceRec's components and key parameters affect its performance?
    \item \textbf{RQ3:} How effectively does ChoiceRec refine user intent across different levels of initial preference ambiguity?
    \item \textbf{RQ4:} How faithfully are interaction questions generated and user choices simulated?
\end{itemize}

\subsection{Experimental Setup}
\label{subsec:exp-setup}

\noindent\textbf{Datasets.}
We evaluate ChoiceRec on three public datasets covering books, movies, and music.
\textit{Amazon Book}~\cite{mcauley2015image}\footnote{\url{https://cseweb.ucsd.edu/~jmcauley/datasets/amazon/links.html}.} contains book reviews and product metadata.
\textit{MovieLens 1M}~\cite{harper2015movielens}\footnote{\url{https://grouplens.org/datasets/movielens/1m}.} provides movie ratings, titles, and genres.
\textit{LastFM}~\cite{cantador2011second}\footnote{\url{https://grouplens.org/datasets/hetrec-2011}.} contains user--artist interactions and music tags.
For each dataset, we retain positive interactions, order each user's interactions chronologically, and split them into training, validation, and test sets at an 8:1:1 ratio.
Appendix~\ref{app:implementation} reports the processed dataset statistics and implementation settings.

\noindent\textbf{Evaluation metrics.}
We evaluate the final ranked list using Recall@K and NDCG@K at $K\in\{5,10\}$.
To evaluate the full interaction process, we also report path success rate (PR@K) and penalized average first-hit round (AR@K). 
PR@K is the fraction of sessions in which at least one target item appears in a top-$K$ list, from the initial recommendation at round 0 through the final allowed interaction round. 
AR@K averages the first-hit round across all sessions, with a penalty for sessions without a hit. 
Lower AR therefore indicates earlier success or fewer failed sessions, whereas higher values are better for the other metrics.

\noindent\textbf{User Simulation.}
At each round, a user simulator selects an option from the presented options according to a target derived from the user's future interactions that remain hidden from the recommender.
For session $u$ at interaction round $t$, $\mathcal{V}_{u,t}^{\mathrm{remain}}$ denotes the validation items not yet observed during interaction, and let $\mathcal{R}_u$ denote the items in the test split.
We define the simulated target direction as the normalized average embedding of their union,

{\small\begin{equation}
\label{eq:simulated-target}
    \theta_{u,t}^*
    =
    \operatorname{Normalize}
    \left(
        \frac{1}{|\mathcal{V}_{u,t}^{\mathrm{remain}} \cup \mathcal{R}_u|}
        \sum_{i\in \mathcal{V}_{u,t}^{\mathrm{remain}} \cup \mathcal{R}_u} e_i
    \right).
\end{equation}}

Newly observed validation items are removed from $\mathcal{V}_{u,t}^{\mathrm{remain}}$, and the target and test-item identities remain available only to the user environment and evaluation.

For ordinary option $j$, let $h_{t,j}=p_{r_j}$ denote the prototype of the $j$-th selected intent cluster defined in Section~\ref{subsec:what-to-ask}.
The simulator assigns it the score $z_{t,j}^{\mathrm{sim}}=h_{t,j}^{\top}\theta_{u,t}^*/\tau_{\mathrm{user}}$.
The \textsc{None} score follows Equation~\ref{eq:none-logit}, with $m_t$ evaluated against $\theta_{u,t}^*$ rather than the memory mean and with temperature $\tau_{\mathrm{none}}$.
At each round, the simulator selects the option with the largest score among the three ordinary options and \textsc{None}.

\noindent\textbf{Implementation details.}
We encode item metadata with BGE-M3~\cite{chen2024m3} and apply PCA as detailed in Appendix~\ref{app:implementation}.
Each session allows at most 15 interaction rounds, and each clarification question contains three ordinary intent options and a fixed \textsc{None} option.
VOI is estimated with 128 Monte Carlo samples using an asking cost of 0.35, while uncertainty-aware ranking uses an exploration weight of 0.1. Appendix~\ref{app:implementation} has the remaining implementation settings.

\noindent\textbf{Baselines.}
We compare eleven baselines in three groups, according to their main recommendation mechanism in this evaluation.
The non-interactive recommenders are \textbf{NCF}~\cite{he2017neural}, \textbf{SASRec}~\cite{kang2018self}, and \textbf{TIGER}~\cite{rajput2023recommender}.
The interactive recommenders are \textbf{MCMIPL}~\cite{zhang2022multiple}, \textbf{PEBOL}~\cite{austin2024bayesian}, \textbf{MACRS}~\cite{fang2024multi}, and \textbf{AFL}~\cite{cai2025agentic}.
The agent-based recommenders are \textbf{TAIRA}~\cite{yu2026thought}, \textbf{InteRecAgent}~\cite{huang2025recommender}, \textbf{MACRec}~\cite{wang2024macrec}, and \textbf{iAgent}~\cite{xu2025iagent}.
We preserve their decision mechanisms while aligning session inputs and ranked outputs with the shared protocol. 
Appendix~\ref{app:baseline-details} describes the baselines and their implementations.

\subsection{Overall Effectiveness and Efficiency (RQ1)}
\label{subsec:overall-performance}

\subsubsection{Overall Performance}
Table~\ref{tab:main-results} shows the comparison of ChoiceRec with all baselines.
(1) ChoiceRec consistently improves final recommendation quality across domains.
It achieves the best result for every metric on all three datasets.
Relative to the strongest baseline on each dataset, its NDCG@10 gains range from 27.0\% to 222.7\%.
(2) The advantage also extends across the interaction path.
ChoiceRec obtains the highest PR on every dataset, with relative PR@10 gains of 40.0\% to 220.3\% over the strongest baselines.

\subsubsection{End-to-End Efficiency}
We compare the average end-to-end wall time per session with PEBOL, MACRec, MACRS, and AFL under the same capped protocols.
ChoiceRec is faster than PEBOL, MACRec, and AFL on every dataset and is fastest overall on MovieLens and LastFM, while MACRS is slightly faster on Book.
Appendix~\ref{app:additional-results} reports the full runtime results, and Appendix~\ref{app:voi-acceleration} explains how caching reusable quantities, batching Monte Carlo evaluation, and applying low-rank updates reduce the cost of VOI selection while preserving its decisions.

\subsection{Component and Parameter Analysis (RQ2)}
\label{subsec:ablations}

\subsubsection{Ablation Studies}
\label{subsec:component-ablations}
\begin{table}[!tbp]
\centering
\small
\setlength{\tabcolsep}{2pt}
\renewcommand{\arraystretch}{1.0}
\caption{Component ablations on Book and LastFM. 
}
\label{tab:frontier-ablation}
\begin{tabular*}{\linewidth}{@{\extracolsep{\fill}}lrrrr@{}}
\toprule
& \multicolumn{2}{c}{Book} & \multicolumn{2}{c}{LastFM} \\
\cmidrule(lr){2-3}\cmidrule(lr){4-5}
Variant & NDCG@5 $\uparrow$ & Recall@5 $\uparrow$& NDCG@5 $\uparrow$ & Recall@5 $\uparrow$\\
\midrule
ChoiceRec & \textbf{0.0363} & \textbf{0.0285} & \textbf{0.1336} & \textbf{0.1025} \\
Full-catalog KMeans & 0.0175 & 0.0127 & 0.0798 & 0.0617 \\
w/o Preserve & 0.0293 & 0.0231 & 0.1046 & 0.0817 \\
w/o Boundary & 0.0174 & 0.0126 & 0.0776 & 0.0605 \\
w/o Explore & 0.0311 & 0.0240 & 0.0829 & 0.0648 \\
Matched even & 0.0289 & 0.0221 & 0.1258 & 0.0994 \\
Matched early & 0.0295 & 0.0238 & 0.1278 & 0.0997 \\
Mean-only update & 0.0235 & 0.0176 & 0.1134 & 0.0876 \\
w/o clarification & 0.0171 & 0.0125 & 0.0800 & 0.0619 \\
w/o ranking bonus & 0.0335 & 0.0256 & 0.1283 & 0.0987 \\
\bottomrule
\end{tabular*}
\end{table}

We ablate decision-sensitive item selection, VOI-based timing, belief refinement, clarification, and the covariance-dependent ranking bonus.
The full-catalog variant clusters all item embeddings, the component variants remove Preserve, Boundary, or Explore, and fixed schedules approximately match VOI's asking budget, with questions spaced evenly across rounds or concentrated in early rounds.
The mean-only variant fixes covariance, while no clarification retains only behavioral feedback.
Table~\ref{tab:frontier-ablation} reports the full results: (1) Decision-sensitive item selection is necessary for effective intent elicitation.
Full-catalog clustering and the removal of any selection component lower both ranking metrics,
(2) VOI-based timing uses the interaction budget more effectively than fixed schedules.
Under approximately matched asking budgets, VOI achieves higher ranking performance than both fixed schedules on both datasets.
(3) Bayesian covariance adaptation and explicit clarification both improve belief refinement.
The full update outperforms the mean-only variant, while disabling clarification causes a larger decrease despite continued behavioral feedback.
(4) The covariance-dependent ranking bonus improves both reported metrics on both datasets, supporting uncertainty-aware reranking.

\subsubsection{Parameter Sensitivity}
\label{subsec:parameter-sensitivity}
We vary the asking cost and ranking exploration weight.
The default asking cost balances ranking quality and interaction effort, while the default exploration weight achieves the highest ranking performance among the tested values on both datasets.
Appendix~\ref{app:parameter-sensitivity} provides the settings and full results.

\subsection{In-Depth Analyses}
\label{subsec:in-depth-analyses}

\subsubsection{Intent Refinement under Ambiguity (RQ3)}
\label{subsec:further-analyses}
\begin{table}[!tbp]
\centering
\small
\setlength{\tabcolsep}{2pt}
\renewcommand{\arraystretch}{1.0}
\caption{Clarification gains across initial-ambiguity groups on LastFM. $G$ is the difference between ChoiceRec and no clarification (No clar.).}
\label{tab:ambiguity-clarification}
\begin{tabular*}{\linewidth}{@{\extracolsep{\fill}}llrrrr@{}}
\toprule
Metric & Group & Initial & Full & No clar. & $G$ \\
\midrule
\multirow{3}{*}{NDCG@5}
& Low    & 0.0765 & 0.1268 & 0.0773 & 0.0495 \\
& Medium & 0.0882 & 0.1455 & 0.0933 & 0.0522 \\
& High   & 0.0670 & 0.1280 & 0.0689 & 0.0591 \\
\midrule
\multirow{3}{*}{NDCG@10}
& Low    & 0.0911 & 0.1464 & 0.0918 & 0.0545 \\
& Medium & 0.0986 & 0.1595 & 0.1031 & 0.0564 \\
& High   & 0.0809 & 0.1513 & 0.0847 & 0.0667 \\
\bottomrule
\end{tabular*}
\end{table}
We measure the additional gain from clarification across different levels of initial preference ambiguity.
We divide sessions into terciles by the standard deviation of cosine similarities between pre-interaction item embeddings and the initial intent direction.
Within each group, full ChoiceRec and the no-clarification control share sessions, initial rankings, behavioral-feedback schedules, and round budgets, with $G$ denoting their final-score difference.
Clarification improves ranking performance beyond the behavior-only control in every group.
For both metrics, $G$ increases from low to medium and high ambiguity, indicating that clarification contributes more when the initial preference evidence is more ambiguous in this setting.
Appendix~\ref{app:intent-tracking}  traces how successive Bayesian updates change the alignment between the intent memory and the simulated target.

\subsubsection{Interaction Fidelity (RQ4)}
\label{subsec:interaction-validation}
To assess whether simulated choices align with human judgments, we conduct an offline log-replay study.
Three annotators independently select from the original options using the visible history and question text, with logged states held fixed.
Table~\ref{tab:human-choice-agreement} reports agreement, mean annotator--simulator Cohen's $\kappa$ ($\bar{\kappa}_{\mathrm{C}}$), and annotator Fleiss' $\kappa$ ($\kappa_{\mathrm{F}}$).
Human--simulator agreement closely matches human--human agreement, indicating close alignment under the sampled logged states and provided histories.
Appendix~\ref{app:interaction-fidelity-details} provides detailed protocols, additional result tables, and generated-choice examples.
We also compare the distilled generator with its teacher and vector-based with API-based user simulation in Appendix~\ref{app:interaction-fidelity-details}, finding comparable question-generation quality and similar aggregate recommendation outcomes. 
\begin{table}[!tbp]
\centering
\small
\renewcommand{\arraystretch}{1.0}
\setlength{\tabcolsep}{2pt}
\caption{Human choice agreement in offline log replay.}
\label{tab:human-choice-agreement}
\begin{tabular*}{\columnwidth}{@{\extracolsep{\fill}}lccccc@{}}
\toprule
Dataset & \shortstack{\# questions}
& \multicolumn{2}{c}{Human--simulator}
& \multicolumn{2}{c}{Human--human} \\
\cmidrule(lr){3-4}\cmidrule(lr){5-6}
& & Agreement & $\bar{\kappa}_{\mathrm{C}}$
  & Agreement & $\kappa_{\mathrm{F}}$ \\
\midrule
Book      & 344 & 93.51\% & 0.901 & 93.02\% & 0.892 \\
MovieLens &  80 & 96.25\% & 0.946 & 94.17\% & 0.916 \\
LastFM    & 163 & 94.07\% & 0.909 & 96.32\% & 0.944 \\
\bottomrule
\end{tabular*}
\end{table}

\section{Conclusion}
\label{sec:conclusion}

This paper introduced ChoiceRec, a choice-based framework for refining users' current intent through adaptive multiple-choice questions.
By presenting explicit intent hypotheses instead of requiring free-form articulation, ChoiceRec reduces the need to formulate preferences from scratch and allows the system to anticipate how each response would update its belief.
Across three public datasets, ChoiceRec consistently outperforms the evaluated baselines in ranking performance and interaction effectiveness.

\clearpage

\bibliographystyle{ACM-Reference-Format}
\balance
\bibliography{bibfile}

\clearpage
\nobalance

\appendix
\section{Implementation and Experiment Details}
\label{app:implementation}

\subsection{Implementation Details}

After retaining positive interactions, we keep users with at least 20 interactions and items with at least 5 interactions.
We sort each user's remaining interactions chronologically (using tag-assignment timestamps for LastFM) and split them into training, validation, and test sets at an 8:1:1 ratio.
All methods use the same partitions.
The validation split is used for model validation by recommenders requiring training and provided as input to other methods according to their design, while held-out test interactions are used only by the user environment and evaluation. In ChoiceRec, validation is revealed progressively during interaction.
Table~\ref{tab:dataset-statistics} summarizes the resulting datasets.

\begin{table}[H]
\centering
\small
\setlength{\tabcolsep}{4pt}
\caption{Statistics after preprocessing. Each user contributes one session. Density is the fraction of observed user--item pairs.}
\label{tab:dataset-statistics}
\begin{tabular}{@{}lrrr@{}}
\toprule
Statistic & Book & MovieLens & LastFM \\
\midrule
Users & 2,107 & 4,731 & 1,648 \\
Items & 7,992 & 3,115 & 2,665 \\
Interactions & 106,047 & 552,056 & 67,098 \\
Density & 0.6298\% & 3.7460\% & 1.5278\% \\
Interactions per user & 50.33 & 116.69 & 40.71 \\

\bottomrule
\end{tabular}
\end{table}

Item text is constructed by concatenating the available title, artist, category or genre, tags, and description fields.
We apply PCA to the 1,024-dimensional L2-normalized BGE-M3 embeddings, reducing them to 256 dimensions for MovieLens and 128 dimensions for Book and LastFM.
Newly observed interactions are appended to the visible history using the same history-encoding rule.

AR@K indexes evaluable Top-$K$ outputs from round 0 rather than internal model actions, and assigns round 16 to sessions without a hit.

The choice-model temperature $\tau$, user-simulation temperature $\tau_{\mathrm{user}}$, and \textsc{None}-response temperature $\tau_{\mathrm{none}}$ are all set to 0.2.
The \textsc{None} alignment threshold is $\delta_{\mathrm{none}}=0.25$, and its covariance expansion factor is $\alpha_{\mathrm{none}}=1.2$.

\subsection{Baseline Details}
\label{app:baseline-details}

\textit{Non-interactive recommenders.}
\textbf{NCF}~\cite{he2017neural} combines generalized matrix factorization and a multilayer perceptron to learn user--item interaction scores.
\textbf{SASRec}~\cite{kang2018self} uses causal self-attention over interaction sequences to predict the next item.
\textbf{TIGER}~\cite{rajput2023recommender} uses residual quantization to construct semantic item identifiers and an encoder--decoder Transformer to generate the next item's identifier for recommendation.

\textit{Interactive recommenders.}
\textbf{MCMIPL}~\cite{zhang2022multiple} learns a multi-interest conversational policy that elicits preferences through multiple-choice questions.
\textbf{PEBOL}~\cite{austin2024bayesian} maintains probabilistic preference beliefs and updates them from answers to language-model-generated questions.
\textbf{MACRS}~\cite{fang2024multi} coordinates planning, response generation, and reflection agents to conduct recommendation conversations.
\textbf{AFL}~\cite{cai2025agentic} models an agentic feedback loop in which recommendation and simulated user feedback inform subsequent decisions.

\textit{Agent-based recommenders.}
\textbf{TAIRA}~\cite{yu2026thought} augments an interactive recommendation agent with thought-guided planning and tool use.
\textbf{InteRecAgent}~\cite{huang2025recommender} uses an LLM planner to invoke recommendation tools and combine their outputs.
\textbf{MACRec}~\cite{wang2024macrec} coordinates specialized agents to retrieve information and produce recommendations.
\textbf{iAgent}~\cite{xu2025iagent} interprets user instructions, reranks candidate items, and refines its decisions through self-reflection.

For a fair comparison, all baseline retrievers use both BGE-based dense retrieval and BM25 over items and their metadata from the current dataset.
Components that call an LLM API use the same DeepSeek model as the ChoiceRec distillation teacher.
For baselines, results are averaged over three random seeds.




\subsection{Posterior Update Details}
\label{app:posterior-update}

This section expands the Laplace update in Equation~\ref{eq:laplace-update}.
For an ordinary choice, the updated mean maximizes the log choice likelihood combined with the Gaussian prior:
\begin{equation}
\label{eq:laplace-map}
\begin{aligned}
\mu_{t+1}
={}&
\arg\max_{\theta}
\Biggl[
\log p\bigl(q_t^{\mathrm{choose}}=q_t^{(j)}
\mid\theta,\mathcal{H}_t, \\
&\qquad
q_t^{\mathrm{choose}}\neq q_t^{(N_{\mathrm{opt}})}\bigr) \\
&\qquad
-\frac{1}{2}
(\theta-\mu_t)^\top
\Sigma_t^{-1}
(\theta-\mu_t)
\Biggr].
\end{aligned}
\end{equation}
The updated covariance is obtained from the local curvature of the posterior around $\mu_{t+1}$:
\begin{equation}
\label{eq:laplace-covariance}
\Sigma_{t+1}
=
\left[
\Sigma_t^{-1}
+
\frac{1}{\tau^2}
X_t^\top
\left(
\operatorname{diag}(\mathbf{v}_t)-\mathbf{v}_t\mathbf{v}_t^\top
\right)
X_t
+
\epsilon I_d
\right]^{-1},
\end{equation}
where
\begin{equation}
\mathbf{v}_t
=
\operatorname{softmax}
\left(
\frac{X_t\mu_{t+1}}{\tau}
\right)
\end{equation}
is the response probability vector evaluated at the updated intent estimate,
$\epsilon>0$ is a small numerical stabilization coefficient, and
$I_d$ is the $d$-dimensional identity matrix.

\subsection{Runtime Results}
\label{app:additional-results}

Table~\ref{tab:runtime} reports the average end-to-end wall time per session under the capped interaction protocols described in Section~\ref{subsec:exp-setup}.
\begin{table}[H]
  \centering
  \footnotesize
  \setlength{\tabcolsep}{4pt}
  \caption{Average end-to-end wall time per session in seconds. Lower is better.}
  \label{tab:runtime}
  \begin{tabular*}{\columnwidth}{@{\extracolsep{\fill}}lrrr@{}}
    \toprule
    Method & Book & MovieLens & LastFM \\
    \midrule
    ChoiceRec & 9.40 & \textbf{6.74} & \textbf{3.23} \\
    PEBOL & 23.21 & 20.64 & 21.32 \\
    MACRec & 12.54 & 10.69 & 9.99 \\
    MACRS & \textbf{8.92} & 8.77 & 10.27 \\
    AFL & 9.53 & 7.70 & 8.23 \\
    \bottomrule
  \end{tabular*}
\end{table}

\subsection{Parameter Sensitivity}
\label{app:parameter-sensitivity}

\begin{figure}[tbp]
  \centering
  \includegraphics[width=0.93\columnwidth]{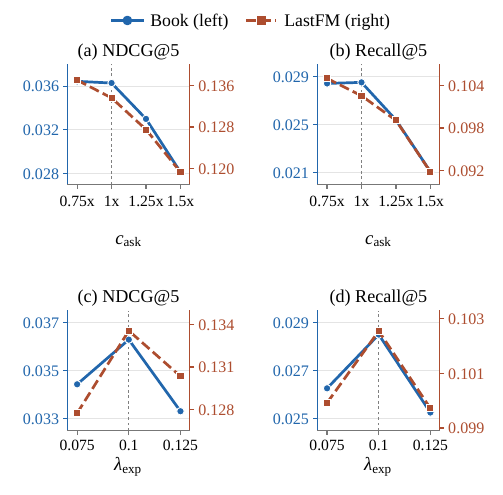}
  \caption{Sensitivity to asking cost (top) and ranking exploration weight (bottom) on Book and LastFM. Dashed lines mark defaults.}
  \Description{Four panels in a two-by-two grid show sensitivity to asking cost and ranking exploration weight. NDCG at 5 and Recall at 5 appear in separate columns. Blue solid curves use the left axis for Book, and orange dashed curves use the right axis for LastFM. Each axis has its own scale. Vertical dashed lines mark default parameters.}
  \label{fig:parameter-sensitivity}
\end{figure}

We test local sensitivity on Book and LastFM by scaling the default asking cost of $0.35$ by $0.75$, $1.0$, $1.25$, and $1.5$.
We separately vary the ranking exploration weight over $\lambda_{\mathrm{exp}}\in\{0.075,0.1,0.125\}$, changing one parameter at a time.
Figure~\ref{fig:parameter-sensitivity} reports NDCG@5 and Recall@5.

Lowering the cost increases the number of questions by 12.9\% on Book and 4.8\% on LastFM, but produces only small and inconsistent changes on Book and gains below 3\% on LastFM.
Higher costs reduce asking further but lower both metrics.
The default exploration weight achieves the highest NDCG@5 and Recall@5 among the tested values on both datasets.

\subsection{Intent Tracking through Belief Updates}
\label{app:intent-tracking}

\begin{figure}[tbp]
  \centering
  \includegraphics[width=0.93\columnwidth]{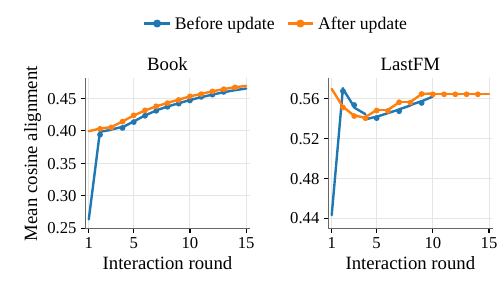}
  \caption{Mean cosine alignment with the simulated target before and after Bayesian belief updates on Book and LastFM.}
  \Description{Two line charts compare mean cosine alignment before and after each Bayesian belief update over 15 interaction rounds on Book and LastFM.}
  \label{fig:intent-alignment}
\end{figure}

To examine whether user feedback moves the belief state toward the simulated preference, we measure cosine alignment between the intent-memory mean and the simulator's target direction, defined in Section~\ref{subsec:exp-setup}, immediately before and after each Bayesian update.
Figure~\ref{fig:intent-alignment} reports the round-wise averages for Book and LastFM.

Post-update alignment exceeds pre-update alignment in the first round on both datasets.
Later trajectories improve gradually on Book and largely stabilize on LastFM as the effect of each new response becomes smaller.

\subsection{Interaction Fidelity Details}
\label{app:interaction-fidelity-details}

\subsubsection{Distilled Choice Generation}

We randomly sample 300 held-out examples to compare the distilled Qwen2.5-1.5B-Instruct student with the DeepSeek teacher.
\begin{table}[tbp]
\centering
\footnotesize
\setlength{\tabcolsep}{6pt}
\caption{Distilled student and teacher on 300 held-out examples.}
\label{tab:distillation}
\begin{tabular}{@{}lcc@{}}
\toprule
Metric & student & teacher \\
\midrule
Schema pass rate & 1.0000 & 1.0000 \\
Hard-constraint pass rate & 0.9767 & 0.9800 \\
Semantic pass rate & 0.9967 & 0.9933 \\
Auxiliary BGE similarity & 0.614 & 0.622 \\
\bottomrule
\end{tabular}
\end{table}

Table~\ref{tab:distillation} evaluates schema validity, hard-constraint compliance, semantic fidelity, and auxiliary BGE similarity, while Figure~\ref{fig:distillation-case-study} shows how intent clusters are expressed as user-facing choices.
Both models achieve 100\% schema pass rates, and the student's semantic pass rate is 99.67\%, compared with 99.33\% for the teacher.
Their hard-constraint pass rates and auxiliary BGE similarity are also close, indicating comparable quality within the evaluated sample.
\begin{figure*}[tp]
\centering
\begingroup
\setlength{\fboxsep}{4pt}
\setlength{\tabcolsep}{3pt}
\renewcommand{\arraystretch}{1.02}
\footnotesize
\fbox{\begin{minipage}[t]{0.465\textwidth}
\raggedright
\textbf{Case 1: Book}\par\smallskip
\textbf{User profile.} Reads nonfiction about technology, society, and real-world change, and prefers concrete ideas with practical impact.\par\smallskip
\textbf{Generated choices}\par
\begin{tabularx}{\linewidth}{@{}l X@{}}
\textbf{A} & Continue with non-fiction that reflects on technology, society, and culture. \\
\textbf{B} & Focus more on narrative-driven accounts of influential people, events, and real-world change. \\
\textbf{C} & Move toward practical books with actionable advice on career growth, investing, or personal development. \\
\textsc{None} & None of these fits what I want. \\
\end{tabularx}
\smallskip
\textbf{Selected: B.} Greater emphasis on real-world narratives, influential figures, and historical events.\par\smallskip
\end{minipage}}
\hfill
\fbox{\begin{minipage}[t]{0.465\textwidth}
\raggedright
\textbf{Case 2: LastFM}\par\smallskip
\textbf{User profile.} Listens to indie and alternative music, preferring emotional atmosphere, British indie, softer rock, and occasional darker tones.\par\smallskip
\textbf{Generated choices}\par
\begin{tabularx}{\linewidth}{@{}l X@{}}
\textbf{A} & Stay with melodic indie and alternative tracks that feel intimate and reflective. \\
\textbf{B} & Lean more into classic guitar-driven rock with a stronger and more energetic feel. \\
\textbf{C} & Try a darker mix of indie textures and heavier influences for a more intense atmosphere. \\
\textsc{None} & None of these fits what I want. \\
\end{tabularx}
\smallskip
\textbf{Selected: A.} Greater emphasis on melodic indie, reflective alternative, and an intimate mood.\par\smallskip
\end{minipage}}
\endgroup
\caption{Illustrative user-facing choices from the distilled choice generator.}
\Description{Two side-by-side examples show user profiles, three generated preference options and a None option, and the selected answer for books and music.}
\label{fig:distillation-case-study}
\end{figure*}

\subsubsection{User Simulator Agreement}

We compare ChoiceRec vector-based and API-based user simulation on 300 aligned sessions, with 100 sessions from each dataset.
\begin{table}[tbp]
\centering
\small
\setlength{\tabcolsep}{3pt}
\renewcommand{\arraystretch}{1.0}
\caption{Comparison of three configurations. Choice agreement is measured under identical options.}
\label{tab:api-vs-vector}
\begin{tabular*}{\columnwidth}{@{\extracolsep{\fill}}lrrr@{}}
\toprule
\multicolumn{4}{l}{\textit{Recommendation outcomes}} \\
& \multicolumn{2}{c}{ChoiceRec} & AFL \\
\cmidrule(lr){2-3}
Metric & Vector-based & API-based & API-based \\
\midrule
Recall@10 & 0.1048 & 0.0990 & 0.0646 \\
NDCG@10 & 0.1019 & 0.0939 & 0.0698 \\
PR@10 & 0.5300 & 0.5267 & 0.3400 \\
\bottomrule
\end{tabular*}

\smallskip
\begin{tabular*}{\columnwidth}{@{\extracolsep{\fill}}lr@{}}
\toprule
\multicolumn{2}{l}{\textit{Cross-simulator agreement within ChoiceRec}} \\
Agreement metric & Value \\
\midrule
Top-10 Jaccard & 0.5718 \\
Success disagreement rate & 1.00\% \\
Choice agreement & 76.66\% \\
\bottomrule
\end{tabular*}
\end{table}
Table~\ref{tab:api-vs-vector} reports Recall@10, NDCG@10, and PR@10.
We additionally evaluate AFL, a strong interactive baseline, on the same sessions using the same API simulator preference evidence.
The two ChoiceRec simulators achieve similar results, while API-based ChoiceRec outperforms
AFL.

\subsubsection{Human Choice Agreement}
\label{app:human-choice-agreement}

This section supplements Table~\ref{tab:human-choice-agreement} in Section~\ref{subsec:interaction-validation} with annotation details and agreement by logged simulator choice.

\noindent\textbf{Annotation protocol.}
We randomly sample 34 sessions per dataset, yielding 102 sessions and 587 round-level questions.
For each logged interaction state, annotators receive the item history visible at that round, the original question, and the same three ordinary options and the \textsc{None} option.
They select the ordinary option that best matches the preference expressed by the visible history, or \textsc{None} when none of the three ordinary options provides a suitable match.
Human--simulator agreement is the fraction of all annotator responses that match the logged simulator choice.
Human--human agreement is the mean of the three pairwise agreement rates over the same questions.
Each question yields three responses, giving 1,761 human responses in total.
For chance-corrected agreement, we average the three unweighted annotator--simulator Cohen's $\kappa$ values and compute Fleiss' $\kappa$ across all three annotators.
Overall agreement and $\kappa$ statistics are computed from the pooled questions.

\noindent\textbf{Annotator characteristics.}
All annotators are adults aged 18 or older who are familiar with online recommendation interfaces and have experience with recommender systems or user-behavior annotation.
They provided informed consent and were compensated at prevailing local market rates.
Recruitment considered non-sensitive demographic characteristics, educational background, and relevant expertise, without collecting sensitive personal attributes.

\noindent\textbf{Agreement by logged simulator choice.}
Table~\ref{tab:human-reference-categories} groups questions by the logged simulator choice.
Agreement exceeds 90\% for every ordinary option in all three datasets, ranging from 90.15\% to 100.00\%.
For the 34 questions with \textsc{None} as the logged simulator choice, annotators selected an ordinary option in 12 of 102 responses (11.76\%).
For the 553 questions with an ordinary logged choice, annotators selected \textsc{None} in only three of 1,659 responses (0.18\%).
Disagreements involving \textsc{None} therefore occur mainly when the simulator rejects all three ordinary options but an annotator accepts one, plausibly because borderline cases are resolved differently from the simulator's numerical threshold.

\begin{table}[H]
\centering
\footnotesize
\setlength{\tabcolsep}{3pt}
\renewcommand{\arraystretch}{0.94}
\caption{Human--simulator agreement by logged simulator choice.}
\label{tab:human-reference-categories}
\begin{tabular*}{\columnwidth}{@{\extracolsep{\fill}}llrc@{}}
\toprule
Dataset & \shortstack{Logged\\choice} & \shortstack{Number of\\questions} & \shortstack{Human--simulator\\agreement} \\
\midrule
\multirow{4}{*}{Book} & Option A & 163 & 96.73\% \\
 & Option B & 88 & 90.15\% \\
 & Option C & 74 & 92.34\% \\
 & \textsc{None} & 19 & 85.96\% \\
\midrule
\multirow{4}{*}{MovieLens} & Option A & 37 & 96.40\% \\
 & Option B & 14 & 100.00\% \\
 & Option C & 14 & 97.62\% \\
 & \textsc{None} & 15 & 91.11\% \\
\midrule
\multirow{4}{*}{LastFM} & Option A & 71 & 91.55\% \\
 & Option B & 39 & 94.02\% \\
 & Option C & 53 & 97.48\% \\
 & \textsc{None} & 0 & -- \\
\bottomrule
\end{tabular*}
\end{table}

\subsection{Numerically Equivalent VOI Acceleration}
\label{app:voi-acceleration}

To reduce the computational cost of the \emph{when-to-ask} decision, we optimize the VOI selector while retaining its objective and decision rule.
The implementation caches the prior entropy, prior factorization, and \textsc{None} posterior entropy, and batches Monte Carlo choice-probability evaluation.

Because the conditional three-way softmax has curvature of rank at most two, Woodbury updates and the matrix determinant lemma replace each high-dimensional Hessian factorization with a core of at most $2\times2$, with fallback to the original solver when the low-rank residual is too large.

On the same fixed sessions with alternating execution order, mean full-VOI time decreases from 1.802 to 0.301 seconds on Book and from 2.016 to 0.449 seconds on MovieLens.
On LastFM, it decreases from 0.077 to 0.060 seconds, corresponding to speedups of $5.99\times$, $4.49\times$, and $1.29\times$, respectively.

\end{document}